\documentclass{webofc}
\usepackage[varg]{txfonts}
\usepackage{booktabs}
\usepackage{xcolor}
\hypersetup{
  colorlinks=true,
  linkcolor={blue},
  citecolor={blue},
  filecolor={blue},
  urlcolor={blue}
}
\usepackage{lineno}
\usepackage{orcidlink}
\newif\ifshowtodos
\showtodosfalse %

\newcommand{\vect}[1]{\boldsymbol{#1}}
\newcommand{\draftfigure}[3][4.0cm]{%
  \IfFileExists{#2}{%
    \includegraphics[width=\linewidth]{#2}%
  }{%
    \fbox{\parbox[c][#1][c]{0.94\linewidth}{%
      \centering\textit{Draft figure placeholder}\\[0.4em]
      \small #3\\[0.4em]
      \footnotesize Expected file: \texttt{\detokenize{#2}}}}
  }%
}

\title{End-to-end fast simulation of the ALICE Zero Degree Calorimeter using generative models}

\author{\firstname{Davide} \lastname{Fuligno}\inst{1,2}\orcidlink{0009-0002-9512-7567}\fnsep
  \thanks{\email{davide.fuligno@cern.ch}}\fnsep
  \thanks{On behalf of the ALICE Collaboration}}

\institute{INFN, Sezione di Trieste, Trieste, Italy
  \and Universit\`a di Pisa, Pisa, Italy}

\abstract{%
Detailed simulation of forward spectator nucleons and their hadronic showers in the ALICE Zero Degree Calorimeters (ZDCs) is computationally demanding and significantly increases the cost of Monte Carlo production.
We present a modular fast-simulation approach in which conditional generative models replace Geant4 shower propagation and directly generate the pre-digitization response of the neutron and proton calorimeters.
A denoising diffusion probabilistic model and a conditional flow-matching model are trained on single spectator nucleons and validated against full simulation.
Both approaches reproduce the main features of the Geant4 response, with complementary trade-offs between accuracy and inference speed.
The conditional flow-matching model provides the fastest generation, while the diffusion model gives slightly better agreement for selected observables.
Overall, the proposed method reduces the ZDC response-generation time by several orders of magnitude and offers a practical route towards including the detector in large-scale ALICE simulation campaigns.
}

\begin{document}
\maketitle

\section{Introduction}
\label{sec:introduction}

The Large Hadron Collider (LHC) at CERN collides proton and ion beams at ultrarelativistic energies.
ALICE is the LHC experiment dedicated to the study of the quark--gluon plasma, a deconfined state of strongly interacting matter produced in heavy-ion collisions~\cite{ALICE:2008ngc}.
Nucleons that do not participate in a nucleus--nucleus collision remain close to the beam direction and are detected as spectators by the ALICE Zero Degree Calorimeters (ZDCs), providing information on the collision geometry and centrality.

A full ZDC Monte Carlo simulation must transport very forward particles over more than 100~m along the LHC beam line and model their hadronic showers in the calorimeters.
ALICE uses Geant4, a general-purpose toolkit for particle transport through matter~\cite{Agostinelli:2002hh}, within the O$^2$ software framework~\cite{ALICE:2015O2}.
In representative Pb--Pb simulations, enabling the ZDC increases the wall-clock time by a factor of 1.72; the detector is therefore disabled by default and absent from large-scale Monte Carlo productions.
Generative surrogates can replace costly calorimeter transport while retaining detector-response distributions relevant for physics analyses~\cite{ATLAS:2022atlfast3,Krause:2025calochallenge}.
Previous studies applied several generative approaches to the ALICE ZDC in pp collisions~\cite{Wojnar:2025zdc,Wojnar:2026fm}.
This work targets spectator protons and neutrons in Pb--Pb collisions, separates beam-line transport from detector-response generation, and compares different models using a common architecture.

\section{The ALICE Zero Degree Calorimeters}
\label{sec:zdc_detector}

\subsection{Detector layout}
\label{subsec:zdc_layout}

The hadronic ZDC comprises two equivalent stations on the A and C sides of the ALICE experiment, at approximately 112.5~m from the interaction point.
Each station contains a neutron calorimeter (ZN), located between the separated beam pipes, and a proton calorimeter (ZP), located outside the outgoing beam pipe~\cite{ALICE:2025zdc}.
Spectator neutrons continue approximately along the beam direction toward the ZN, whereas spectator protons are deflected toward the ZP by the D1 separation dipole.
The ZN acceptance in pseudorapidity is $|\eta|>8.8$, while the ZP covers the $6.5<|\eta|<7.4$ region.

The ZN and ZP are quartz-fiber sampling calorimeters with silica fibers embedded longitudinally in dense absorbers~\cite{ALICE:2008ngc,Arnaldi:2006zdc}.
The ZN uses a tungsten-alloy absorber and measures $7.04\times7.04\times100~\mathrm{cm}^{3}$, corresponding to approximately $8.7$ interaction lengths; its 44 grooved slabs form a $44\times44$ array of fibers with a $365~\mu\mathrm{m}$ core diameter and a $1.6~\mathrm{mm}$ pitch.
The ZP uses brass and measures $12\times22.4\times150~\mathrm{cm}^{3}$, corresponding to approximately $8.2$ interaction lengths, with $550~\mu\mathrm{m}$ fibers spaced by $4~\mathrm{mm}$.
In both detectors, the fibers run parallel to the nominal particle direction and transport Cherenkov light to photomultiplier tubes at the rear face.
The results below refer to one ZN--ZP pair and apply identically to the corresponding detectors on the opposite side of the interaction point.

\subsection{Detector response and channel representation}
\label{subsec:zdc_response}
\begin{figure}[htb]
    \centering
    \begin{minipage}[c]{0.485\linewidth}
        \centering
        \IfFileExists{figures/zn_front_face.jpg}{\includegraphics[width=\linewidth,height=4.5cm,keepaspectratio]{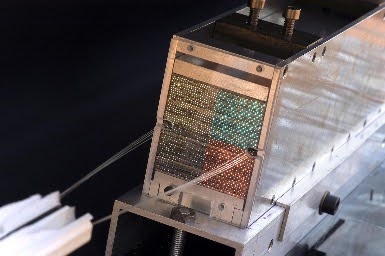}}{\fbox{\parbox[c][4.5cm][c]{0.92\linewidth}{\centering ZN front-face photograph}}}
    \end{minipage}
    \hfill
    \begin{minipage}[c]{0.485\linewidth}
        \centering
        \IfFileExists{figures/zn_geant4_response.png}{\includegraphics[width=\linewidth,height=4.5cm,keepaspectratio]{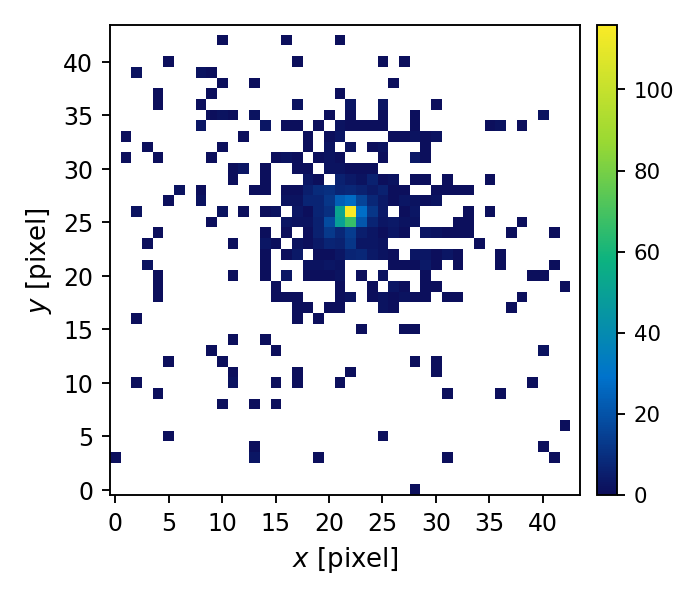}}{\fbox{\parbox[c][4.5cm][c]{0.92\linewidth}{\centering Geant4 fiber-response map}}}
    \end{minipage}
    \caption{Front face of the ZN, showing the $44\times44$ fiber arrangement (left)~\cite{CERN:ZDCPhoto2003}, and example of fiber-level response, obtained with the O2 full-simulation workflow and Geant4 11.2.0 for a single 2.68~TeV neutron generated with the AEGIS GeneratorSpectators plug-in~\cite{AliceO2Group:GeneratorSpectators}.}
    \label{fig:zn_detector_response}
\end{figure}

A nucleon entering the calorimeter produces a hadronic shower whose charged particles generate Cherenkov light in the quartz fibers. In the Geant4-based ZDC simulation, the light response is obtained from parameterized light-yield tables for charged particles traversing the fibers, yielding a two-dimensional spatial map of the calorimeter response, as illustrated in Fig.~\ref{fig:zn_detector_response}.

The alternating fibers are routed either to a common photomultiplier or to one of four tower photomultipliers, so each calorimeter provides five pre-digitization channels~\cite{ALICE:2008ngc}.
For one ZN--ZP pair, the fast-simulation target is
\begin{equation}
    \vect{x}=\left(x_{\mathrm{ZN},\mathrm{C}},x_{\mathrm{ZN},1},\ldots,x_{\mathrm{ZN},4},x_{\mathrm{ZP},\mathrm{C}},x_{\mathrm{ZP},1},\ldots,x_{\mathrm{ZP},4}\right),
    \label{eq:response_vector}
\end{equation}
where each component is a photon count and $\mathrm{C}$ denotes the common channel.
This representation retains the quantities passed to digitization while discarding fiber-level information that is not independently read out.

\section{Fast-simulation strategy and reference dataset}
\label{sec:dataset}

\subsection{Conventional and fast-simulation workflows}
\label{subsec:fastsim_strategy}

\begin{figure}[h]
    \centering
    \IfFileExists{figures/zdc_fastsim_workflow.png}{\includegraphics[width=0.92\linewidth]{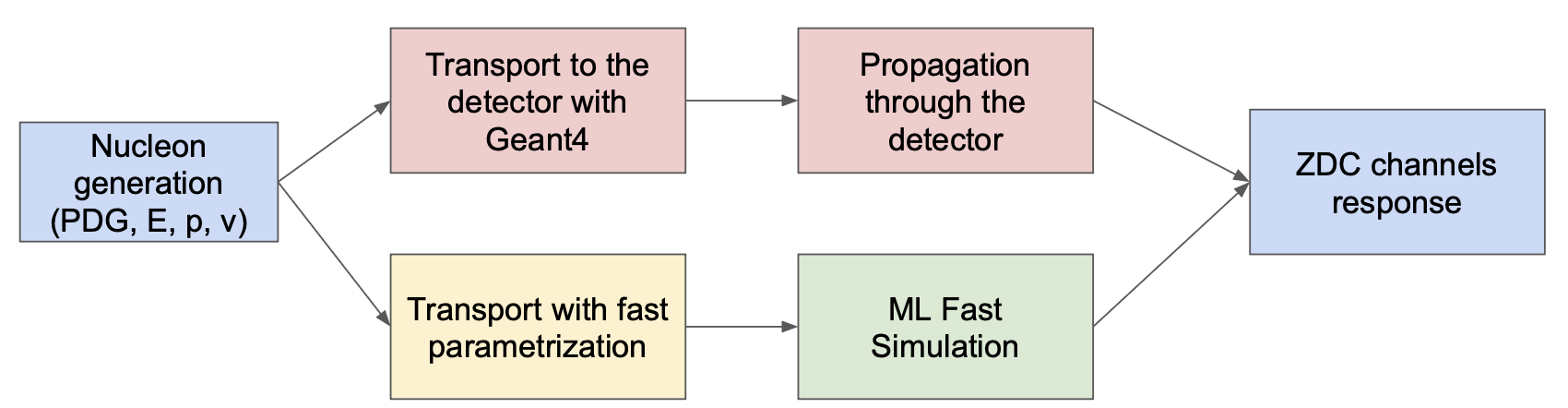}}{\fbox{\parbox[c][4.5cm][c]{0.88\linewidth}{\centering ZDC fast-simulation workflow\\[0.5em]\scriptsize \texttt{figures/zdc\_fastsim\_workflow.png}}}}
    \caption{Conventional and fast ZDC simulation workflows. The fast chain replaces the beam-line transport with an optics parameterization and the calorimeter propagation with a conditional generative model.}
    \label{fig:fastsim_workflow}
\end{figure}

In the conventional O$^2$ workflow, an event generator produces spectator nucleons and Geant4 transports them through the LHC beam line, simulates their interactions and hadronic showers in the ZDC, and records the resulting Cherenkov response.
The fiber signals are then grouped into the ten channels of Eq.~\eqref{eq:response_vector}.
In the fast workflow, a parameterization of the LHC beam optics determines the particle impact position, while a conditional generative model replaces the calorimeter propagation and directly samples the channel response.
For events with multiple spectators, the model is evaluated independently for each nucleon and the resulting outputs are summed linearly since no saturation effects are foreseen. This is consistent with the additive treatment of the Geant4-based simulation.
Figure~\ref{fig:fastsim_workflow} summarizes the two workflows.

\subsection{Reference sample and preprocessing}
\label{subsec:reference_sample}

The reference sample was produced with the O$^2$ full-simulation workflow and Geant4~11.2.0.
Single neutrons and protons were generated with the \texttt{GeneratorSpectators} plug-in in AEGIS~\cite{AliceO2Group:GeneratorSpectators} at a beam energy of 2.68~TeV per nucleon.
The configuration includes the primary-vertex distribution, the spectator-emission window, and the intrinsic Fermi momentum.
Simulating one primary per event provides an unambiguous correspondence between the incident nucleon and its ZDC response.
The full sample contains 2.2 million events, comprising 1.1 million neutron and 1.1 million proton events. Ten per cent was reserved as an independent test sample and used only once, after all model and analysis choices had been fixed; the remaining 90\% formed the development sample, of which 90\% was used for training and the remaining 10\% for validation. All splits were stratified by particle species, preserving a 50:50 neutron-to-proton ratio in each subset.
For each event, the following conditioning vector is extracted
\begin{equation}
    \vect{c}=\left(\mathrm{PDG},E,V_x,V_y,p_x,p_y,p_z\right),
    \label{eq:condition}
\end{equation}
where $(V_x,V_y)$ is the impact position on the calorimeter plane and the remaining variables identify the particle and its four-momentum.
The target, defined in Eq.~(\ref{eq:response_vector}), is retained for both species, including the smaller response in the opposite calorimeter, so that one joint model learns the complete response and its correlations.
Continuous inputs and targets are standardized using the model-development sample and transformed back to photon counts after generation.

\section{Conditional generative models and validation methodology}
\label{sec:models}

\subsection{DDPM and conditional flow matching}
\label{subsec:generative_methods}

Since identical particle conditions can produce different shower responses, the model must learn the conditional distribution of $\vect{x}$ given $\vect{c}$ rather than a deterministic mapping.
A Denoising Diffusion Probabilistic Model (DDPM) learns to remove Gaussian noise from corrupted Geant4 responses and generates samples by iteratively denoising an initial random vector~\cite{Ho:2020ddpm}.
The required sequence of network evaluations is the main source of its inference cost.

In contrast, a Conditional Flow-Matching (CFM) model instead learns a time-dependent velocity field that continuously transports a Gaussian base distribution toward the Geant4 response distribution~\cite{Lipman:2023fm}.
Samples are obtained by integrating the resulting ordinary differential equation, requiring substantially fewer sequential network evaluations for the configuration used here.
Both methods use their standard conditional formulations and are compared with identical data, conditioning variables, and network backbones.

\subsection{Validation protocol and metrics}
\label{subsec:metrics}

For each model, a ten-channel response is generated for every event in the complete test sample, and the procedure is repeated 20 times with independent generation seeds. For each realization, the generated distributions are compared with the fixed Geant4 test sample for neutron-only, proton-only, and combined samples, and the reported metrics are averaged over the 20 realizations.
An event-by-event error is not meaningful because the generated and reference showers are independent stochastic realizations.
Therefore, the one-dimensional Wasserstein distance $W_1$ is used to compare individual channel distributions, quantifying discrepancies in position, width, and tails directly in photon counts.
Since the agreement of the channel marginals does not ensure that their correlations are reproduced, the Sliced Wasserstein Distance (SWD) averages $W_1$ over a fixed set of 200 random projections of the multivariate response~\cite{Bonneel:2015swd} is also considered.
All metrics are evaluated after transforming the generated response back to photon-count space.

Furthermore, a complementary metric compares the relative event-to-event width of the summed five-channel response, following related validation studies of generative calorimeter models~\cite{ATLAS:2022atlfast3}.
For particle species $s$ and detector group $D\in\{\mathrm{ZN},\mathrm{ZP}\}$, it is defined as
\begin{equation}
    S_{s,D}=\sum_{j\in D}x_j,
    \qquad
    R_{s,D}=\frac{\sigma(S_{s,D})}{\mu(S_{s,D})},
    \qquad
    \mathrm{RB}_{s,D}=\left|\frac{R_{s,D}^{\mathrm{fast}}-R_{s,D}^{\mathrm{Geant4}}}{R_{s,D}^{\mathrm{Geant4}}}\right|,
    \label{eq:resolution_bias}
\end{equation}
where $S_{s,D}$ is the summed photon response, $R_{s,D}$ is its relative width, and $\mathrm{RB}_{s,D}$ is the absolute fractional deviation from Geant4.
The $\mathrm{RB}_{s,D}$ metric, called the resolution bias in the following, is dimensionless, and a value close to zero indicates agreement in the relative response fluctuations.

\subsection{Common architecture}
\label{subsec:architecture}

\begin{figure}[hbt]
    \centering
    \begin{minipage}[h]{0.385\linewidth}
        \centering
        \IfFileExists{figures/swd_all10_vs_time_us_DDPM.png}{\includegraphics[width=\linewidth,height=4.0cm,keepaspectratio]{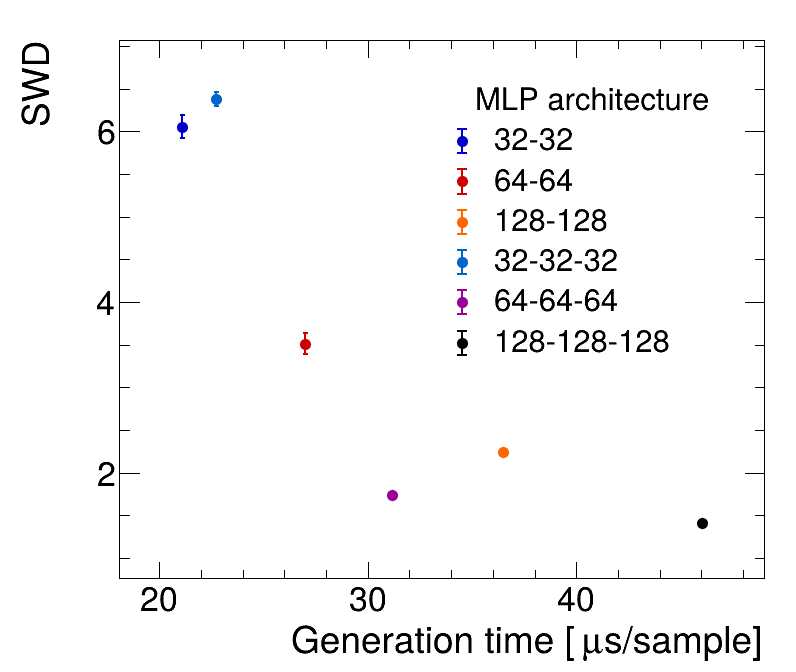}}{\fbox{\parbox[c][4.0cm][c]{0.92\linewidth}{\centering DDPM architecture-scan plot\\[0.5em]\scriptsize \texttt{figures/DDPM\_swd\_all10\_vs\_time\_us.png}}}}
        \par\vspace{0.2em}
        \small\textbf{(a)} DDPM
    \end{minipage}
    \hfill
    \begin{minipage}[h]{0.385\linewidth}
        \centering
        \IfFileExists{figures/swd_all10_vs_time_us_CFM.png}{\includegraphics[width=\linewidth,height=4.0cm,keepaspectratio]{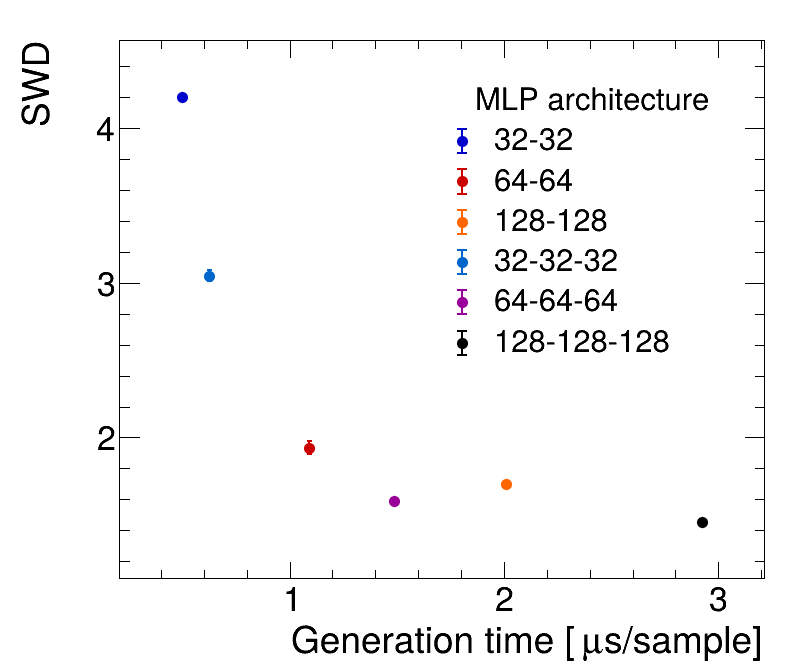}}{\fbox{\parbox[c][4.0cm][c]{0.92\linewidth}{\centering CFM architecture-scan plot\\[0.5em]\scriptsize \texttt{figures/CFM\_swd\_all10\_vs\_time\_us.png}}}}
        \par\vspace{0.2em}
        \small\textbf{(b)} CFM
    \end{minipage}
    \caption{Validation-set total SWD, computed over all ten output channels, versus generation time for the DDPM (left) and CFM (right) architecture scans.}
    \label{fig:architecture_scan}
\end{figure}

Both models use the same multi-layer perceptron (MLP) backbone with a SiLU activation function~\cite{pytorch_silu}, which receives the current ten-channel state, the generative time, and the standardized condition vector and returns either the DDPM noise estimate or the CFM velocity field.
Several network depths and widths were evaluated considering the validation SWD and the generation time, as shown in Fig.~\ref{fig:architecture_scan}.
A three-layer network with 128 nodes per layer gives the lowest SWD among the stable configurations tested and was therefore selected for both models.
Larger networks showed overfitting and less stable generation without consistent improvements in validation performance, while the compact ten-channel target did not motivate a convolutional architecture.

\section{Results}
\label{sec:results}

\subsection{Channel-level agreement}
\label{subsec:channel_agreement}

\begin{figure}[htb]
    \centering
    \includegraphics[width=0.40\linewidth]{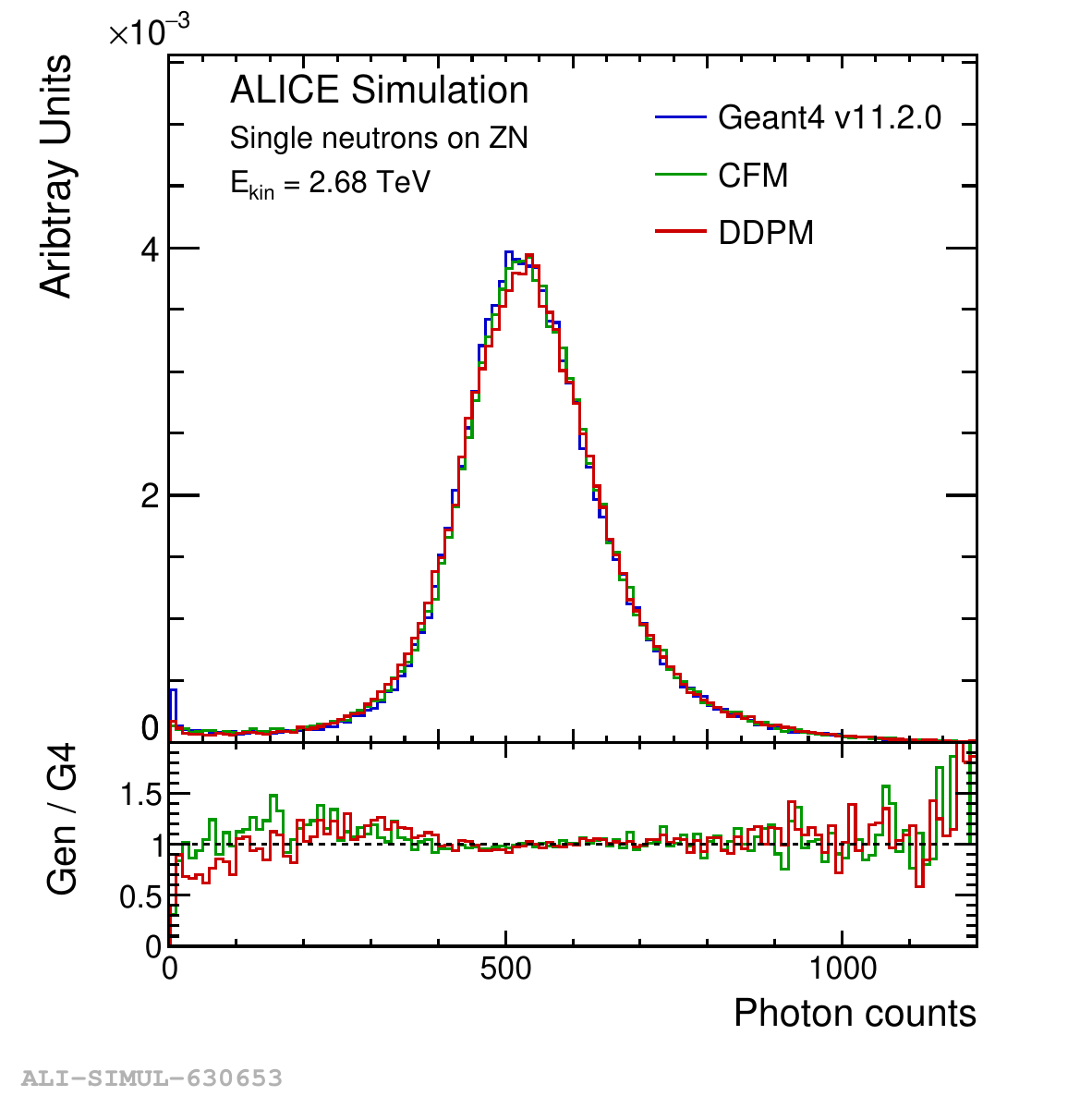}%
    \includegraphics[width=0.40\linewidth]{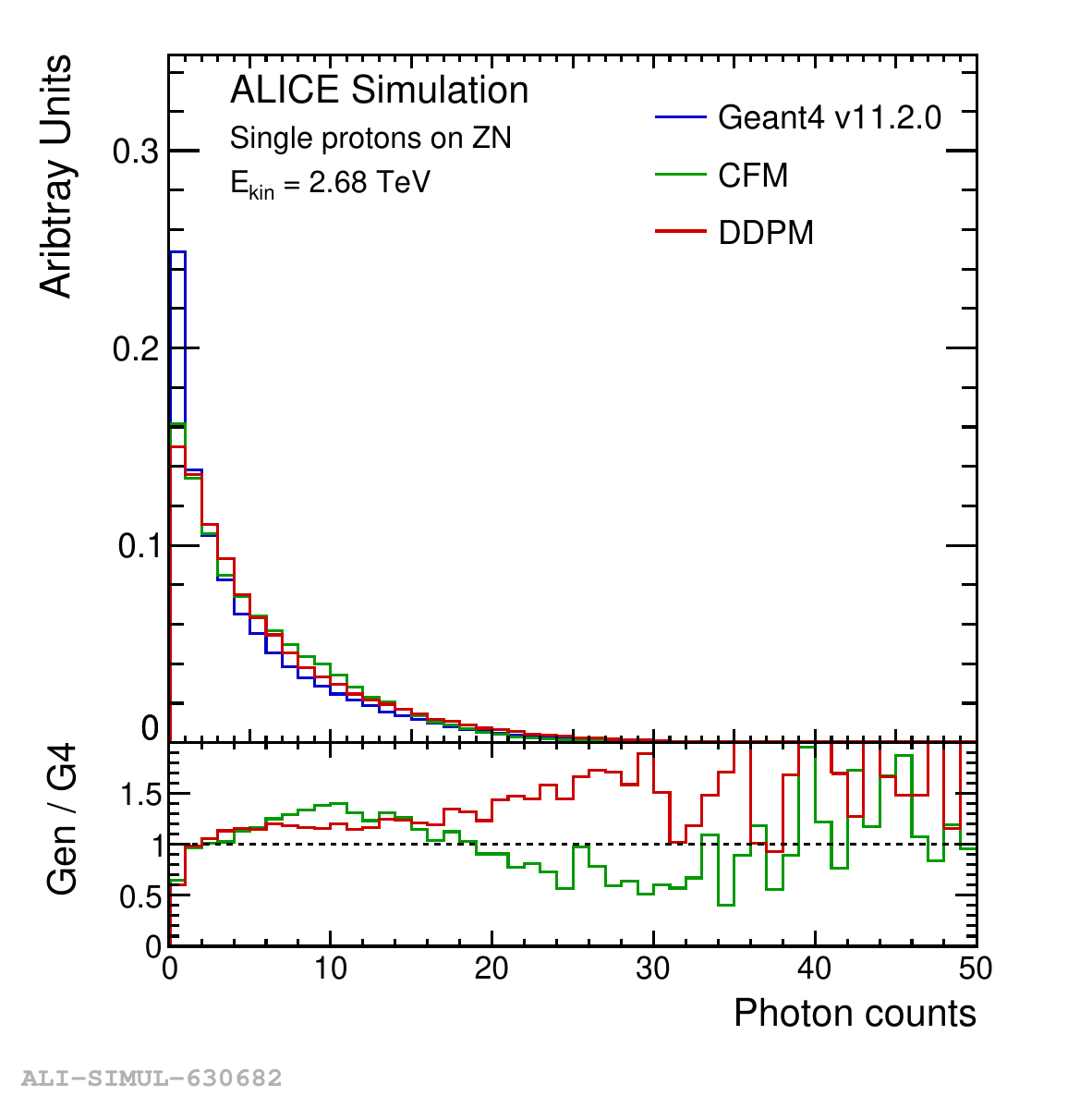}\\
    \includegraphics[width=0.40\linewidth]{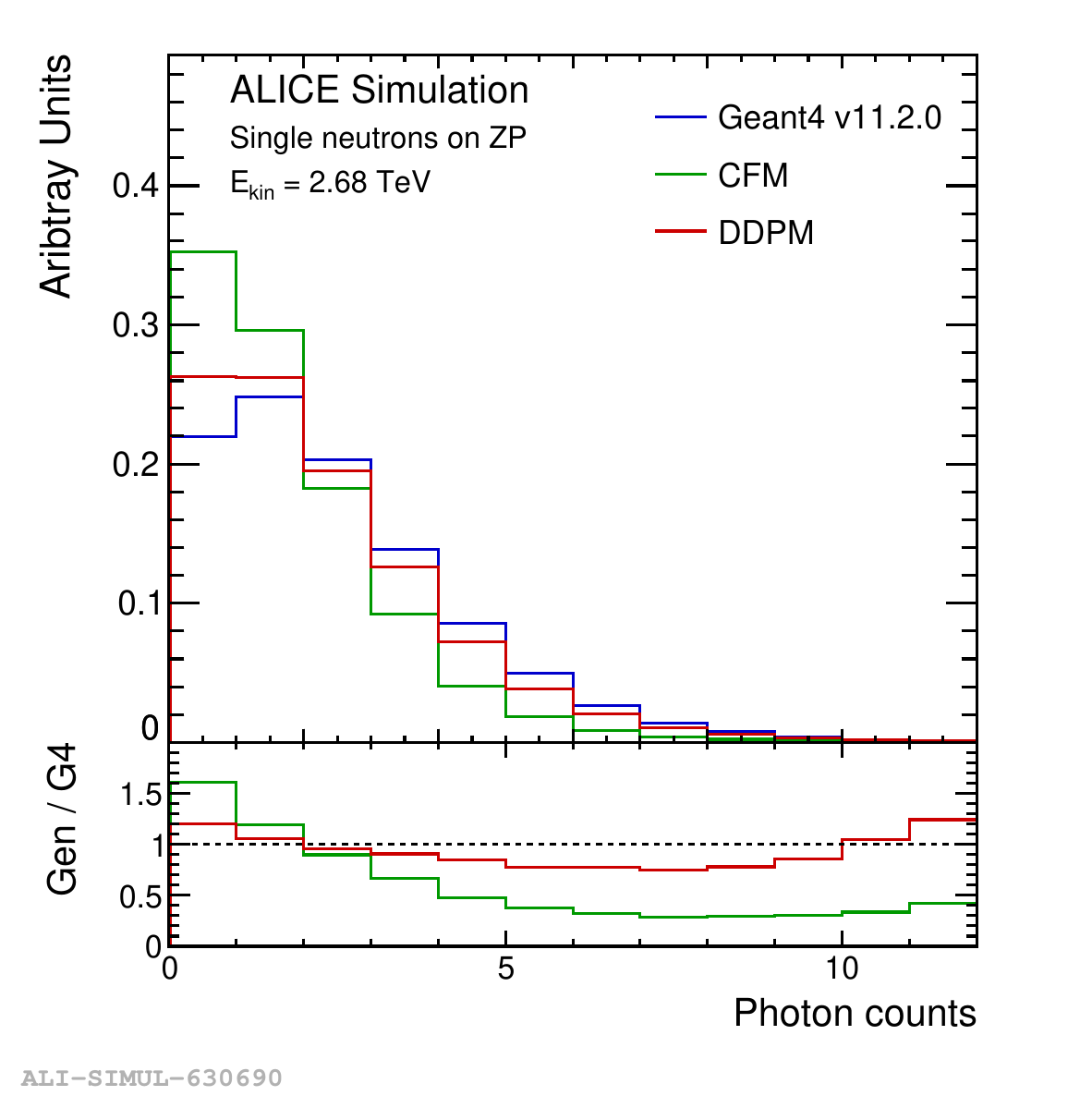}%
    \includegraphics[width=0.40\linewidth]{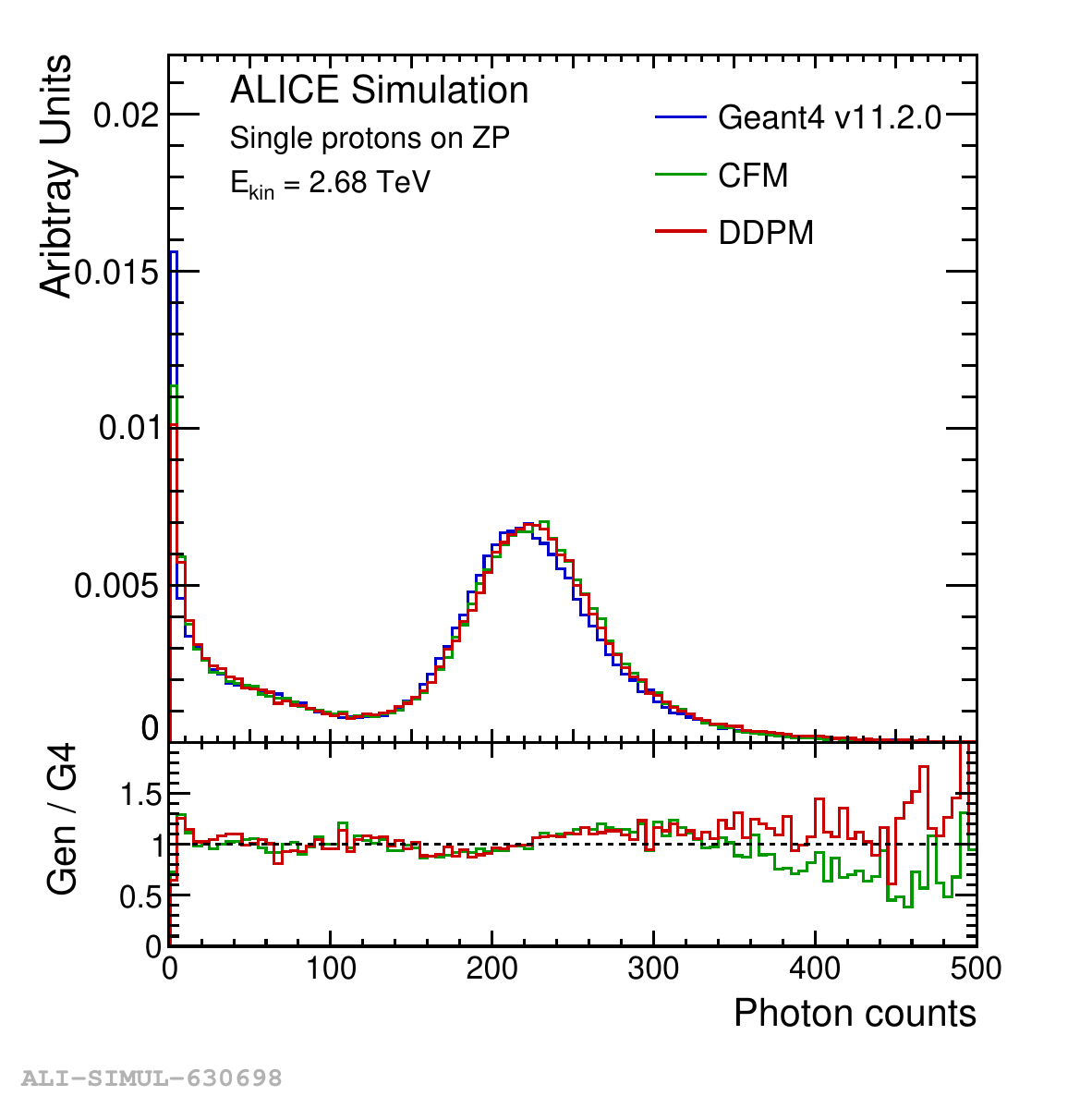}
    \caption{Channel-level comparison of the CFM and DDPM outputs with the Geant4 reference simulation for the common ZDC channels. All histograms are normalized to unit area, accounting for bin widths. From left to right and top to bottom: ZN response to neutron primaries, ZN response to proton primaries, ZP response to neutron primaries, and ZP response to proton primaries.}
    \label{fig:validation}
\end{figure}

Figure~\ref{fig:validation} compares the ZN and ZP common-channel distributions obtained with the CFM and DDPM models with the Geant4 reference for neutron and proton primaries.
Both models reproduce the peak position and overall width of the dominant neutron response in the ZN and the proton response in the ZP.
The smaller cross-calorimeter responses are more challenging to reproduce because their distributions contain a large fraction of zero or near-zero values followed by rapidly falling tails.
For neutron primaries in the ZP, CFM model does not fully reproduce the response distribution, overestimating the first-bin probability by approximately 60\%.
This discrepancy will be investigated further, although its absolute scale is only a few photons, much smaller than the mean proton response in the ZP.

\subsection{Accuracy--throughput trade-off}
\label{subsec:quantitative_results}

Before interpreting the aggregate SWD values, the one-dimensional Wasserstein distance is examined separately for each channel and for neutron-only, proton-only, and combined samples.
For both models, the channel-wise distances remain consistently of order one in photon-count units, with no single channel dominating the overall discrepancy.
This indicates that the differences between the generated and Geant4 distributions are small and comparable across the ten response components.
Since all channels represent the same physical quantity and remain on a common scale, the SWD is therefore evaluated directly in photon-count space without additional channel-wise standardization.

\begin{table}[bt]
    \centering
    \caption{Summary of the performance of the selected three-layer MLP configurations. The sliced Wasserstein distance (SWD) is computed in photon-count space, while the resolution bias is dimensionless; lower values indicate better agreement with the reference simulation for both metrics. Inference times are preliminary measurements obtained in Python on an NVIDIA L4 GPU.}
    \label{tab:results}
    \begin{tabular}{lcc}
        \toprule
        Quantity & CFM & DDPM \\
        \midrule
        SWD on ZN & \textbf{1.204} & 1.434 \\
        SWD on ZP & 1.555 & \textbf{1.426} \\
        Total SWD & 1.451 & \textbf{1.417} \\
        Resolution bias, neutrons & 0.85\% & \textbf{0.37\%} \\
        Resolution bias, protons & \textbf{0.64\%} & 1.11\% \\
        \midrule
        Generation time & \textbf{2.9 $\mu$s/sample} & 46.0 $\mu$s/sample \\
        \bottomrule
    \end{tabular}
\end{table}

Table~\ref{tab:results} summarizes the aggregate accuracy metrics and generation performance for the selected architectures.
Neither model is uniformly superior across all accuracy metrics.
The CFM model gives a lower SWD for ZN, whereas the DDPM gives a lower SWD for ZP and a slightly lower value for the complete ten-channel response.
DDPM is closer to Geant4 for the reported neutron response resolution, while CFM is closer for the proton response.
All reported resolution-bias magnitudes are at or below 1.11\%.
The total SWD values differ by approximately 2.4\%, whereas the measured generation times differ by a factor of approximately 16.
Therefore, the CFM model provides substantially higher throughput with only a small degradation in the aggregate SWD.
DDPM may remain attractive in applications where its modest improvement in selected accuracy metrics outweighs the additional sampling cost.

A full Geant4 shower simulation requires $\mathcal{O}(10~\mathrm{s})$ per forward nucleon in the configuration used here.
The preliminary GPU generation times of 2.9 and 46.0~$\mu$s per sample correspond to speedups of approximately five to seven orders of magnitude with respect to the full simulation.
CPU inference remains in the range of tens to hundreds of microseconds per sample.
The reported generation times refer only to model inference in the Python environment in batch mode and should not be interpreted as the end-to-end latency of the complete fast-simulation chain.
The final choice of model for production will also require validation of downstream digitized, reconstructed, and physics-level observables.

\section{Integration status, limitations, and outlook}
\label{sec:integration}

The trained detector-response models is intended to be exported from PyTorch to ONNX and evaluated in C++ with ONNX Runtime~\cite{ONNXRuntime}.
The exported graph will include input standardization, network evaluation, the DDPM denoising loop or CFM ODE integration, and the inverse transformation to the physical response space.
O$^2$ will only provide the random sampling input and the conditional variables describing the primary particle, while the model-specific inference logic remains encapsulated in ONNX.
Integration into O$^2$ is currently in progress, and the generation times reported in Table~\ref{tab:results} therefore exclude the associated interface overhead.

The present training and validation are restricted to single spectator protons and neutrons and to the ten pre-digitization ZDC channels.
For events with multiple spectators, independently generated single-nucleon responses are summed component by component, consistently with the additive treatment of the Geant4-based simulation.
Contributions from collision products, including photons entering the ZDC acceptance, are not yet included.
The model has also been validated only for the beam energy and optics configuration represented in the training sample.

As a future development, the current fast parameterization of spectator transport is planned to be replaced by a machine-learning surrogate conditioned on the relevant LHC beam and optics parameters.
The transport and detector-response models would then be combined in a modular ONNX-based inference chain, allowing either component to be updated independently while exposing a single inference interface to O$^2$.

\section{Conclusions}
\label{sec:conclusions}

A conditional generative fast simulation of the ALICE hadronic ZDC response has been developed using a joint ten-channel representation of ZN and ZP. 
DDPM and CFM models based on the same three-layer MLP reproduce the principal Geant4 response features and yield reported resolution-bias magnitudes below 1.2\%. Their total SWD values are similar, but CFM generates samples approximately 16 times faster on the current GPU benchmark. 
Relative to the full-simulation cost, both approaches provide a preliminary speed-up of five to seven orders of magnitude. The completion of the O$^2$ integration and validation after digitization and reconstruction are the main remaining steps towards use in future ALICE Monte Carlo productions.

\bibliography{biblio}

@article{ALICE:2008ngc,
  author  = {{ALICE Collaboration}},
  title   = {The {ALICE} experiment at the {CERN} {LHC}},
  journal = {JINST},
  volume  = {3},
  pages   = {S08002},
  year    = {2008},
  doi     = {10.1088/1748-0221/3/08/S08002}
}

@article{Arnaldi:2006zdc,
  author  = {Arnaldi, R. and others},
  title   = {The Neutron Zero Degree Calorimeter for the {ALICE} experiment},
  journal = {Nucl. Instrum. Meth. A},
  volume  = {564},
  pages   = {235--242},
  year    = {2006},
  doi     = {10.1016/j.nima.2006.03.044}
}

@article{ALICE:2025zdc,
  author        = {Zugravel, Stefan Cristi},
  collaboration = {ALICE},
  title         = {Performance of the {ALICE} Zero Degree Calorimeters in {LHC} {Run 3}},
  journal       = {EPJ Web Conf.},
  volume        = {320},
  pages         = {00014},
  year          = {2025},
  doi           = {10.1051/epjconf/202532000014}
}

@article{Agostinelli:2002hh,
  author  = {Agostinelli, S. and others},
  title   = {{Geant4}---a simulation toolkit},
  journal = {Nucl. Instrum. Meth. A},
  volume  = {506},
  pages   = {250--303},
  year    = {2003},
  doi     = {10.1016/S0168-9002(03)01368-8}
}

@article{ATLAS:2022atlfast3,
  author  = {{ATLAS Collaboration}},
  title   = {{AtlFast3}: The next generation of fast simulation in {ATLAS}},
  journal = {Comput. Softw. Big Sci.},
  volume  = {6},
  pages   = {7},
  year    = {2022},
  doi     = {10.1007/s41781-021-00079-7}
}

@article{Krause:2025calochallenge,
  author  = {Krause, Claudius and others},
  title   = {{CaloChallenge} 2022: A community challenge for fast calorimeter simulation},
  journal = {Rep. Prog. Phys.},
  volume  = {88},
  number  = {11},
  pages   = {116201},
  year    = {2025},
  doi     = {10.1088/1361-6633/ae1304}
}

@article{Wojnar:2025zdc,
  author  = {Wojnar, Maksymilian and Majerz, Emilia and Dzwinel, Witold},
  title   = {Fast Simulation of the Zero Degree Calorimeter Responses with Generative Neural Networks},
  journal = {Comput. Softw. Big Sci.},
  volume  = {9},
  pages   = {1},
  year    = {2025},
  doi     = {10.1007/s41781-025-00130-x}
}

@article{Wojnar:2026fm,
  author  = {Wojnar, Maksymilian},
  title   = {Even Faster Simulations with Flow Matching: A Study of Zero Degree Calorimeter Responses},
  journal = {Comput. Phys. Commun.},
  volume  = {319},
  pages   = {109936},
  year    = {2026},
  doi     = {10.1016/j.cpc.2025.109936}
}

@inproceedings{Ho:2020ddpm,
  author    = {Ho, Jonathan and Jain, Ajay and Abbeel, Pieter},
  title     = {Denoising Diffusion Probabilistic Models},
  booktitle = {Advances in Neural Information Processing Systems},
  volume    = {33},
  pages     = {6840--6851},
  year      = {2020},
  eprint    = {arXiv:2006.11239}
}

@inproceedings{Lipman:2023fm,
  author    = {Lipman, Yaron and Chen, Ricky T. Q. and Ben-Hamu, Heli and Nickel, Maximilian and Le, Matthew},
  title     = {Flow Matching for Generative Modeling},
  booktitle = {International Conference on Learning Representations},
  year      = {2023},
  eprint    = {arXiv:2210.02747},
  doi       = {10.48550/arXiv.2210.02747}
}

@article{Bonneel:2015swd,
  author  = {Bonneel, Nicolas and Rabin, Julien and Peyr\'e, Gabriel and Pfister, Hanspeter},
  title   = {Sliced and {Radon} {Wasserstein} Barycenters of Measures},
  journal = {J. Math. Imaging Vis.},
  volume  = {51},
  pages   = {22--45},
  year    = {2015},
  doi     = {10.1007/s10851-014-0506-3}
}

@misc{ONNXRuntime,
  author       = {{ONNX Runtime developers}},
  title        = {{ONNX Runtime}},
  howpublished = {\url{https://onnxruntime.ai/}},
  year         = {2025},
  note         = {{Software, version 1.22.0; accessed 3 September 2026}}
}

@misc{AliceO2Group:GeneratorSpectators,
  author       = {{ALICE O2 Group}},
  title        = {{GeneratorSpectators} plug-in in the {ALICE} Event-Generator Interface for Simulation ({AEGIS})},
  howpublished = {\url{https://github.com/AliceO2Group/AEGIS/tree/master/GeneratorSpectators}},
  year         = {2026},
  note         = {{Software repository; accessed 12 August 2026}}
}

@misc{pytorch_silu,
  author       = {{PyTorch Contributors}},
  title        = {{SiLU} --- {PyTorch} Documentation},
  howpublished = {\url{https://docs.pytorch.org/docs/stable/generated/torch.nn.SiLU.html}},
  year         = {2026},
  note         = {{Accessed 3 September 2026}}
}

@misc{CERN:ZDCPhoto2003,
  author       = {{CERN}},
  title        = {{ALICE} Zero Degree Calorimeter ({ZDC})},
  year         = {2003},
  howpublished = {CERN Document Server},
  url          = {https://cds.cern.ch/record/626569},
  note         = {Photograph CERN-EX-0307002-02; accessed 18 September 2026}
}

@techreport{ALICE:2015O2,
  author      = {{ALICE Collaboration}},
  title       = {Technical Design Report for the Upgrade of the {Online--Offline} Computing System},
  institution = {CERN},
  number      = {CERN-LHCC-2015-006; ALICE-TDR-019},
  address     = {Geneva},
  year        = {2015},
  url         = {https://cds.cern.ch/record/2011297}
}

\end{document}